\documentclass[12pt,a4paper]{article}
\usepackage[utf8]{inputenc}
\usepackage[T1]{fontenc}
\usepackage{amsmath,amssymb,amsfonts,amsthm}
\usepackage{bm}
\usepackage{mathtools}
\usepackage{graphicx}
\usepackage{hyperref}
\usepackage{booktabs}
\usepackage{enumitem}
\usepackage[margin=2.5cm]{geometry}
\usepackage{cite}
\usepackage{float}
\usepackage{tikz}
\usepackage{pgfplots}
\pgfplotsset{compat=1.18}
\usepackage{array}

\newtheorem{theorem}{Theorem}[section]

\newtheorem{proposition}[theorem]{Proposition}
\theoremstyle{definition}

\theoremstyle{remark}
\newtheorem{remark}[theorem]{Remark}

\newcommand{\E}{\mathbb{E}}

\title{\textbf{From Babel to Nehemiah: Attention, Dignity, and the Possibility of a Social Leap}}
\author{
Nazaria Solferino\\
Department of Economics, Statistics and Business\\
Universitas Mercatorum, Rome\footnote{Corresponding Author: nazaria.solferino@unimercatorum.it}}
\date{}

\begin{document}
\maketitle

\begin{abstract}
\noindent Inspired by the encyclical \emph{Magnifica Humanitas}, this paper studies a society that can be trapped in an equilibrium---\emph{Babel}---where extractive algorithms colonize attention and erode dignity, even though a better equilibrium---\emph{Nehemiah}---is available. We model the state of the society as the average orientation of its members, and we derive the social welfare function from the individual choices of attention and relational time. The welfare function has two local maxima, which are the two equilibria. The government chooses a tax on extractive design, a subsidy to relational time, and public investment in education. We derive the government's first-order conditions and show analytically how each instrument affects the welfare gap, the policy map, and the expected transition time. The tax and the subsidy tilt the welfare function toward Nehemiah; education flattens it and reduces the barrier. The three instruments are complements: the marginal effect of each is larger when the others are in place. We derive closed-form expressions for the policy map and the transition time, and we discuss how the model can be tested with existing data and the EU Digital Services Act as a case study.

\medskip
\noindent\textbf{Keywords:} digital economy, relational goods, platform regulation, coordination failure, social transitions.

\medskip
\noindent\textbf{JEL Classification:} D91, H23, L51, O33, Z12.
\end{abstract}

\section{Introduction}
\label{sec:intro}

The encyclical \emph{Magnifica Humanitas} \cite{magnifica} opens with a question: \textit{does technology make life on earth more human and more worthy of man?} The answer it develops is a map of two opposing archetypes. \emph{Babel} is the logic of domination, addiction, concentration of power, reduction of the person to a performance or a datum. \emph{Nehemiah} is the ``building site'' of shared reconstruction, care for bonds, participation, and service to the common good.

The encyclical addresses five interconnected problems: attention capture, polarization and disinformation, the ``transhumanist promise'' of technological self-redemption, the link between digital dynamics and peace, and the erosion of interior silence and relational depth. Against these, it proposes a new educational alliance, an ecology of communication, a ``hygiene of attention'', a disarmament of Artificial Intelligence (AI), and a rediscovery of fragility as a place of grace.

From an economic standpoint, the diagnosis can be restated in three propositions. First, attention is a common-pool resource: its over-exploitation generates a negative externality on relational goods, so the decentralized equilibrium features over-extraction. Second, the platform economy is a coordination failure: because platforms internalize advertising revenue but not the social cost of attention capture, the laissez-faire equilibrium features excessive extractivity, and no single agent can unilaterally move the system to a better equilibrium, because the value of relational time depends on how many others also choose it. Third, the transition from Babel to Nehemiah is a collective-action problem: it requires a critical mass of coordinated changes, and its probability depends on the size of the barrier between the two equilibria.

The paper formalizes these three propositions in a unified model with three state variables and three policy instruments. The state of the society is the average orientation of its members. Given the state, each agent chooses attention time and relational time to maximize her own utility. The government chooses a tax on extractive design, a subsidy to relational time, and public investment in education to maximize the utilitarian aggregate of individual utilities. We derive the government's first-order conditions, and we show how each instrument affects the welfare gap, the policy map, and the transition time.

The paper makes four contributions. First, it derives the social welfare function from the individual choices rather than assuming it. Second, it derives the government's problem and its first-order conditions, making the transmission from instruments to welfare explicit. Third, it derives the comparative statics of the welfare gap, the policy map, and the transition time with respect to each instrument, and it shows that the three instruments are complements. Fourth, it discusses how the model suggests several testable implications and illustrates them with the EU Digital Services Act as a case study.

The rest of the paper is organized as follows. Section~\ref{sec:litreview} reviews the literature. Section~\ref{sec:model} presents the model: primitives (Section~\ref{sec:environment}), the state variables (Section~\ref{sec:stocks}), the individual choices (Section~\ref{sec:choices}), the private incentive (Section~\ref{sec:incentive}), the government's problem (Section~\ref{sec:government}), and the welfare potential with its two equilibria (Section~\ref{sec:potential}). Section~\ref{sec:analysis} derives the policy map (Section~\ref{sec:policy_map}) and the expected transition time (Section~\ref{sec:transition}), and it shows the comparative statics with respect to the instruments. Section~\ref{sec:figures} presents the figures. Section~\ref{sec:discussion} draws the policy implications and discusses the empirical suggestions. Section~\ref{sec:conclusion} concludes.

\begin{figure}[H]
\centering
\begin{tikzpicture}[scale=0.95]
  \node[font=\bfseries\large] at (0,5.5) {The Five Dimensions of Human Flourishing};
  \node[font=\bfseries, blue!70!black] at (-3.5,4.5) {BABEL};
  \node[font=\bfseries, orange!70!black] at (3.5,4.5) {NEHEMIAH};
  \draw[thick, blue!40] (-6.5,4.2) -- (-0.5,4.2);
  \draw[thick, orange!50] (0.5,4.2) -- (6.5,4.2);
  \node[font=\bfseries\small, anchor=east] at (-7,3.5) {Attention};
  \draw[thick, blue!70!black, fill=blue!20, rounded corners=2pt] (-6.6,3.3) rectangle (-6.0,3.7);
  \fill[blue!70!black] (-6.3,3.45) circle (0.03);
  \node[font=\scriptsize, blue!70!black, anchor=west, text width=4.5cm] at (-5.7,3.5) {\textbf{Captured}: infinite scroll, notifications, autoplay.};
  \draw[thick, orange!70!black, fill=orange!20] (-0.1,3.3) rectangle (0.5,3.7);
  \draw[thick, orange!70!black] (0.2,3.3) -- (0.2,3.7);
  \node[font=\scriptsize, orange!70!black, anchor=west, text width=4.5cm] at (0.7,3.5) {\textbf{Free}: people, work, silence, rest.};
  \node[font=\bfseries\small, anchor=east] at (-7,2.4) {Bonds};
  \fill[blue!70!black] (-6.3,2.4) circle (0.1);
  \node[font=\scriptsize, blue!70!black, anchor=west, text width=4.5cm] at (-5.7,2.4) {\textbf{Isolated}: many contacts, few friends.};
  \fill[orange!70!black] (0.0,2.3) circle (0.08);
  \fill[orange!70!black] (0.3,2.5) circle (0.08);
  \fill[orange!70!black] (0.3,2.1) circle (0.08);
  \draw[thick, orange!60!black] (0.0,2.3) -- (0.3,2.5);
  \draw[thick, orange!60!black] (0.0,2.3) -- (0.3,2.1);
  \node[font=\scriptsize, orange!70!black, anchor=west, text width=4.5cm] at (0.7,2.4) {\textbf{Connected}: family, neighbours, community.};
  \node[font=\bfseries\small, anchor=east] at (-7,1.3) {Dignity};
  \fill[blue!70!black] (-6.2,1.4) circle (0.08);
  \draw[thick, blue!70!black] (-6.2,1.3) .. controls (-6.3,1.1) and (-6.1,1.0) .. (-6.2,0.95);
  \node[font=\scriptsize, blue!70!black, anchor=west, text width=4.5cm] at (-5.7,1.3) {\textbf{Eroded}: the person becomes a profile, a datum.};
  \fill[orange!70!black] (0.15,1.4) circle (0.08);
  \draw[very thick, orange!70!black] (0.15,1.3) -- (0.15,1.0);
  \node[font=\scriptsize, orange!70!black, anchor=west, text width=4.5cm] at (0.7,1.3) {\textbf{Flourishing}: an end, never a means.};
  \node[font=\bfseries\small, anchor=east] at (-7,0.2) {Trust};
  \draw[thick, blue!70!black] (-6.5,0.2) -- (-6.3,0.2);
  \draw[thick, blue!70!black] (-6.1,0.2) -- (-5.9,0.2);
  \fill[blue!70!black] (-6.3,0.2) circle (0.03);
  \fill[blue!70!black] (-6.1,0.2) circle (0.03);
  \node[font=\scriptsize, blue!70!black, anchor=west, text width=4.5cm] at (-5.7,0.2) {\textbf{Low}: suspicion, polarization, outrage.};
  \draw[very thick, orange!70!black, rounded corners=3pt] (0.0,0.2) -- (0.15,0.0) -- (0.3,0.2);
  \draw[very thick, orange!70!black, rounded corners=3pt] (0.3,0.2) -- (0.45,0.0) -- (0.6,0.2);
  \node[font=\scriptsize, orange!70!black, anchor=west, text width=4.5cm] at (0.7,0.2) {\textbf{High}: cooperation, dialogue, patience.};
  \node[font=\bfseries\small, anchor=east] at (-7,-0.9) {Time};
  \draw[thick, blue!70!black] (-6.5,-0.9) -- (-6.3,-0.9);
  \draw[thick, blue!70!black] (-6.1,-0.7) -- (-5.9,-0.7);
  \draw[thick, blue!70!black] (-6.4,-1.1) -- (-6.2,-1.1);
  \node[font=\scriptsize, blue!70!black, anchor=west, text width=4.5cm] at (-5.7,-0.9) {\textbf{Fragmented}: minutes scattered across screens.};
  \draw[very thick, orange!70!black] (0.3,-0.9) circle (0.18);
  \node[font=\scriptsize, orange!70!black, anchor=west, text width=4.5cm] at (0.7,-0.9) {\textbf{Integrated}: a day with a rhythm, a rest.};
\end{tikzpicture}
\caption{The five dimensions of human flourishing. The two equilibria differ along all five dimensions, and the differences are not independent: attention capture erodes bonds, eroded bonds erode dignity, eroded dignity erodes trust, and eroded trust fragments time.}
\label{fig:dimensions}
\end{figure}
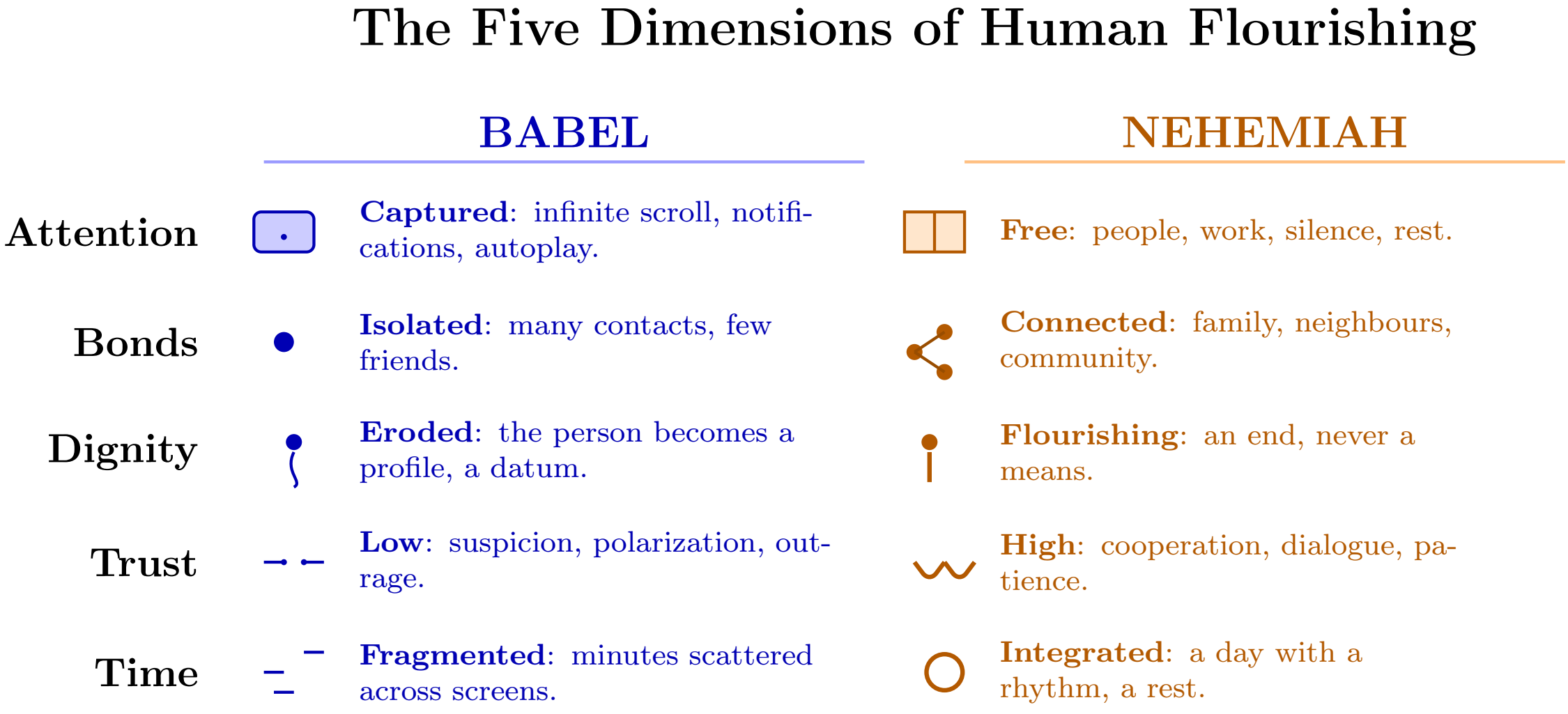

Figure~\ref{fig:dimensions} anticipates, in an infographic, the contrast that the model will formalize.

\section{Literature Review}
\label{sec:litreview}

The paper sits at the intersection of four strands of literature.

\paragraph{Platform economics and the attention market.} Rochet and Tirole \cite{rochet2003} and Armstrong \cite{armstrong2006} established the two-sided market framework, and subsequent work extended it to advertising-financed platforms where users pay with attention \cite{anderson2012, decorniere2016}. The psychological costs of attention capture are typically modelled as a convex cost or a disutility of ads; recent empirical work has documented the negative causal effects of social media on mental health \cite{allcott2020, braghieri2022}, and the literature on digital addiction \cite{allcott2022} has begun to address internal conflicts, but it remains within a classical decision-theoretic framework. The broader cultural critique of the attention economy has been developed by Wu \cite{wu2016}. What is missing is a model that treats the attention-relational trade-off as a coordination problem with multiple equilibria, and that derives the role of the policy instruments from the government's problem.

\paragraph{Economics of well-being, social capital, and dignity.} The encyclical's emphasis on dignity and relationality resonates with the capabilities approach of Sen \cite{sen1999} and Nussbaum \cite{nussbaum2011}, and with the economics of happiness surveyed by Bruni \cite{bruni2007} and by Stiglitz, Sen, and Fitoussi \cite{stiglitz2010}. Social capital has been operationalized by Coleman \cite{coleman1988}, by Putnam \cite{putnam2000}, and by Fukuyama \cite{fukuyama1995}. The literature on relational goods, developed by Gui and Sugden \cite{gui2005} and by Becchetti, Bruni, and Zamagni \cite{becchetti2020}, has shown that interpersonal relationships are a primary source of well-being that markets can either support or erode, and that they have the structure of public goods. The theory of common-pool resources developed by Ostrom \cite{ostrom1990} provides the natural framework for thinking about attention as a resource that can be governed but not priced. What is missing is a model that treats relational capital as a public good with a law of motion, and that formalizes its interaction with the attention economy.

\paragraph{Coordination failure and transitions between equilibria.} The model belongs to the literature on coordination games with multiple equilibria \cite{cooper1990, young1998}. The stochastic formulation---a diffusion process with a drift and a noise term---is a standard tool in this literature, used to study technology adoption, financial crises, and regime shifts. The expected transition time depends exponentially on the ratio between the barrier and the intensity of the idiosyncratic shocks. We use it as an economic tool: the noise captures the heterogeneity of individual experimentation, and the barrier captures the coordination cost. What is missing is a model that connects the transition probability to the policy instruments through the government's problem.

\paragraph{Polarization, disinformation, and conflict.} The literature on echo chambers \cite{cinelli2021, sunstein2017} shows that algorithmic curation can increase affective polarization, and the link between social media and real-world violence has been documented by M\"{u}ller and Schwarz \cite{muller2021}. Economic models of conflict \cite{berman2011} treat technology as a factor that shifts the offensive/defensive balance, but do not model the feedback from societal polarization to conflict propensity. The model in this paper abstracts from polarization and conflict: it focuses on the attention-relational trade-off, and it mentions polarization and conflict in the policy discussion as an important extension.

\paragraph{The contribution.} The paper derives the social welfare function from the individual choices of attention and relational time, derives the government's first-order conditions for the three policy instruments, and shows analytically how each instrument affects the welfare gap, the policy map, and the transition time. Existing work either describes the interior life, as the encyclical and the philosophical literature do, or models the platform economy, as the economics of two-sided markets does, but does not connect the two through a tractable government's problem.

\section{The Model}
\label{sec:model}

\subsection{Primitives and Welfare}
\label{sec:environment}

There are $N$ agents. Each agent allocates a unit of time between attention $a_i \in [0,1]$ (time spent on platforms where content is selected by an algorithm) and relational time $r_i \in [0,1]$ (time spent in face-to-face relationships). The residual $1 - a_i - r_i$ is labour time. We normalize the wage to one, so consumption is
\begin{equation}
c_i = 1 - a_i - r_i + B,
\label{eq:consumption}
\end{equation}
with $B$ a lump-sum transfer.

The state of the society is the average orientation $m \in [-1,1]$, where $+1$ is pure Nehemiah and $-1$ is pure Babel. In symmetric equilibrium, each agent's orientation equals the aggregate. The utility of agent $i$ is
\begin{equation}
U_i = \ln c_i + \beta_D D_i + J\, m_i m + \Gamma(R,E,\tau_{TH})\sqrt{1-m_i^2},
\label{eq:utility}
\end{equation}
where:
\begin{itemize}
\item $D_i = r_i - \kappa a_i \bar{\mathcal{E}}$ is \textbf{dignity}: the current quality of the person's relational life, given by relational time minus the damage of extractive attention. The parameter $\kappa > 0$ measures how much an hour of attention spent on an extractive platform erodes dignity, and $\bar{\mathcal{E}}$ is the average extractivity of the attention experience.
\item The term $J\, m_i m$ is the \textbf{coordination preference}: the agent benefits from being aligned with the average orientation $m$.
\item $\Gamma(R,E,\tau_{TH}) = \Gamma_0 + \Gamma_R R + \Gamma_E E - \Gamma_T \tau_{TH}$ is the \textbf{value of deliberation}, which increases with relational capital $R$ and education $E$, and decreases with the transhumanist cultural index (as defined in the encyclical) $\tau_{TH}$.
\end{itemize}

The utility has four components. Consumption enters logarithmically. Dignity enters linearly. The coordination term is linear in the agent's own orientation times the aggregate. The deliberation term is maximized at $m_i = 0$ and zero at $m_i = \pm 1$.

There are $J$ platforms. Platform $j$ chooses extractivity $e_j$ and pro-relational quality $h_j$. Profit is
\begin{equation}
\pi_j = p_A A_j - C(e_j,h_j) - \tau_e e_j + s_h h_j,
\label{eq:profit}
\end{equation}
with $A_j = \sum_i s_{ij} a_i$, $p_A$ the advertising price, $C(\cdot)$ convex, and $\tau_e, s_h$ the policy instruments. In laissez-faire, $e_j \to 1$: the platform does not internalize the erosion of the user's capacity for deliberation.

Each agent maximizes her own $U_i$. The government maximizes the utilitarian aggregate
\begin{equation}
W = \frac{1}{N}\sum_{i=1}^N U_i.
\label{eq:welfare}
\end{equation}
In the symmetric equilibrium, all agents choose the same time allocation, so $U_i$ is identical across $i$ and $W$ equals the common utility level. We write $W = W(m)$ to denote the aggregate welfare at the symmetric equilibrium with state $m$. This is not a representative-agent assumption: it is a property of the symmetric equilibrium, and it is what makes the model tractable.

\subsection{The State Variables}
\label{sec:stocks}

Three state variables enter the value of deliberation. They are the only dynamic variables of the model.

\paragraph{Relational capital $R$.} It is a public good, non-rival and non-excludable:
\begin{equation}
\dot{R} = \mu \bar{r} - \delta_R R - \eta \bar{a}\bar{\mathcal{E}} + \iota \bar{h}.
\label{eq:R}
\end{equation}
It is produced by relational time, depreciated at rate $\delta_R$, depleted by extractive attention, augmented by pro-relational design. In the utility, $R$ enters $\Gamma$: a society with more relational capital values the capacity to keep alternatives open.

\paragraph{Education $E$.} It is accumulated through public investment and depreciated at rate $\delta_E$:
\begin{equation}
\dot{E} = G - \delta_E E.
\label{eq:E}
\end{equation}
In the utility, $E$ enters $\Gamma$: a more educated person has more alternatives to compare and values the capacity to keep them open.

\paragraph{Transhumanist cultural index $\tau_{TH}$.} It is produced by extractive attention and reduced by relational capital and education:
\begin{equation}
\dot{\tau}_{TH} = \iota_1 \bar{a}\bar{\mathcal{E}} - \iota_3 R - \iota_4 E.
\label{eq:TH}
\end{equation}
It enters $\Gamma$ with a negative sign: a culture that promises technological salvation denies the value of human limit and vulnerability, and therefore makes deliberation seem pointless.

\paragraph{The state of the society $m$.} It is the aggregate outcome of the individual choices, and its evolution is modelled as a reduced-form coordination process (Section~\ref{sec:transition}). What the paper does is characterize the welfare at each state $m$, and then study the transition between the welfare maxima.

\subsection{Individual Choices Given the State}
\label{sec:choices}

Given the state $m$ and the state variables, each agent chooses attention $a_i$ and relational time $r_i$ to maximize $U_i$ subject to $a_i + r_i \le 1$ and \eqref{eq:consumption}. The first-order conditions yield
\begin{align}
a_i &= a_0 - \chi_a m, \quad \chi_a > 0, \label{eq:choice_a}\\
r_i &= r_0 + \chi_r m, \quad \chi_r > 0, \label{eq:choice_r}
\end{align}
where $a_0, r_0$ are the optimal choices at $m = 0$. A higher $m$ means a society more oriented toward Nehemiah; given that state, each agent chooses less attention and more relational time.

\begin{remark}[Micro-foundation of the linear relations]
The linear relations \eqref{eq:choice_a}--\eqref{eq:choice_r} are the reduced form of a quadratic micro-foundation. If the utility of the agent includes quadratic costs of attention and relational time, $\frac{\phi_a}{2}a_i^2$ and $\frac{\phi_r}{2}r_i^2$, and the individual orientation is $m_i = \gamma_r r_i - \gamma_a a_i$, then the first-order conditions give \eqref{eq:choice_a}--\eqref{eq:choice_r} with $\chi_a = J\gamma_a/\phi_a$ and $\chi_r = J\gamma_r/\phi_r$. The derivation is in the Technical Appendix, available upon request. The log specification in \eqref{eq:utility} is the reduced form used throughout the paper; the quadratic micro-foundation is what makes the linear relations exact.
\end{remark}

Substituting \eqref{eq:choice_a}--\eqref{eq:choice_r} into consumption and dignity:
\begin{align}
c(m) &= c_0 + (\chi_a - \chi_r) m, \quad c_0 = 1 - a_0 - r_0 + B, \label{eq:c-m}\\
D(m) &= D_0 + (\chi_r + \kappa\chi_a\bar{\mathcal{E}}) m, \quad D_0 = r_0 - \kappa a_0\bar{\mathcal{E}}. \label{eq:D-m}
\end{align}
Consumption decreases with $m$ if $\chi_r > \chi_a$ (Nehemiah-oriented societies work less and consume less). Dignity increases with $m$, both because relational time rises ($\chi_r$) and because attention falls ($\kappa\chi_a\bar{\mathcal{E}}$).

These two equations are the bridge between the individual choices and the social welfare function. This is where $a_i$ and $r_i$ enter the final result.

\subsection{The Private Incentive}
\label{sec:incentive}

The private benefit of Nehemiah over Babel is the difference in utility between $m_i = +1$ and $m_i = -1$, evaluated at the optimal time allocation conditional on $m_i$ and holding the aggregates fixed:
\begin{equation}
\Delta^{\text{priv}} \equiv U_i(+1) - U_i(-1).
\label{eq:Delta-def}
\end{equation}

There are two channels. The consumption channel: when $m_i = +1$, consumption is $c_0 + \chi_a - \chi_r$; when $m_i = -1$, it is $c_0 - \chi_a + \chi_r$. The difference is
\begin{equation}
\Delta^{\text{priv}}_{\text{cons}} = \ln\!\left(\frac{c_0 + \chi_a - \chi_r}{c_0 - \chi_a + \chi_r}\right).
\label{eq:Delta-cons}
\end{equation}
The dignity channel: when $m_i = +1$, dignity is $r_0 + \chi_r - \kappa(a_0 - \chi_a)\bar{\mathcal{E}}$; when $m_i = -1$, it is $r_0 - \chi_r - \kappa(a_0 + \chi_a)\bar{\mathcal{E}}$. The difference is
\begin{equation}
\Delta^{\text{priv}}_{\text{dign}} = 2\beta_D(\chi_r + \kappa\chi_a\bar{\mathcal{E}}).
\label{eq:Delta-dign}
\end{equation}
The total private benefit is
\begin{equation}
\Delta^{\text{priv}} = \underbrace{\ln\!\left(\frac{c_0 + \chi_a - \chi_r}{c_0 - \chi_a + \chi_r}\right)}_{\text{consumption}} + \underbrace{2\beta_D(\chi_r + \kappa\chi_a\bar{\mathcal{E}})}_{\text{dignity}}.
\label{eq:Delta}
\end{equation}
The sign depends on which effect dominates. If the consumption effect is small, the dignity effect dominates and $\Delta^{\text{priv}} > 0$.

The individual choices of attention and relational time enter $\Delta^{\text{priv}}$ through $\chi_a$ and $\chi_r$. They also enter the state variables through $\bar{a}$ and $\bar{r}$, which appear in the laws of motion for $R$ and $\tau_{TH}$. And the state variables enter $\Gamma$.

\subsection{The Government's Problem}
\label{sec:government}

The government chooses a tax on extractive design $\tau_e$, a subsidy to relational time $s_r$, and public investment in education $G$ to maximize welfare $W(m^*)$, where $m^*$ is the equilibrium state given the policy. The budget constraint is
\begin{equation}
G + \sum_i B_i = \tau_e \sum_j e_j - s_r \sum_i r_i.
\label{eq:budget}
\end{equation}
The policy enters the model through two parameters:
\begin{equation}
\Delta = \Delta^{\text{priv}} + \underbrace{\tau_e\bar{e} + s_r\bar{r} + \Delta_0}_{\Delta^{\text{ext}}}, \qquad \Gamma = \Gamma_0 + \Gamma_R R + \Gamma_E E - \Gamma_T\tau_{TH}.
\label{eq:Delta-and-Gamma}
\end{equation}
The tax and the subsidy enter the structural bias $\Delta$; education enters the value of deliberation $\Gamma$, directly (through $E$) and indirectly (through its effect on $\tau_{TH}$).

The government's first-order conditions are the analytical core of the paper, because they show how each instrument affects welfare. By the envelope theorem, the derivative of $W(m^*)$ with respect to each instrument is the partial derivative, since the derivative with respect to $m$ vanishes at the optimum.

\paragraph{The tax on extractive design.}
\begin{equation}
\frac{\partial W}{\partial \tau_e} = W_\Delta \cdot \frac{\partial \Delta}{\partial \tau_e} = W_\Delta \cdot \bar{e}.
\label{eq:FOC-tau}
\end{equation}
Since $W_\Delta = m^* > 0$ when the society is on the Nehemiah side and $\bar{e} > 0$, the tax raises welfare. The marginal benefit is proportional to the average extractivity $\bar{e}$.

\paragraph{The subsidy to relational time.}
\begin{equation}
\frac{\partial W}{\partial s_r} = W_\Delta \cdot \frac{\partial \Delta}{\partial s_r} = W_\Delta \cdot \bar{r}.
\label{eq:FOC-s}
\end{equation}
The marginal benefit is proportional to the average relational time $\bar{r}$.

\paragraph{Public investment in education.} Education enters through two channels: directly through $E$ in $\Gamma$, and indirectly by reducing $\tau_{TH}$, which raises $\Gamma$ further:
\begin{equation}
\frac{\partial W}{\partial G} = W_\Gamma\left(\frac{\partial \Gamma}{\partial E} + \frac{\partial \Gamma}{\partial \tau_{TH}}\cdot\frac{\partial \tau_{TH}}{\partial E}\right)\frac{\partial E}{\partial G}.
\label{eq:FOC-G}
\end{equation}
Using $\partial E/\partial G = 1/\delta_E$, $\partial \Gamma/\partial E = \Gamma_E$, $\partial \Gamma/\partial \tau_{TH} = -\Gamma_T$, and $\partial \tau_{TH}/\partial E = -\iota_4/\delta_{TH}$ in steady state, this becomes
\begin{equation}
\frac{\partial W}{\partial G} = \frac{W_\Gamma}{\delta_E}\left(\Gamma_E + \Gamma_T\frac{\iota_4}{\delta_{TH}}\right) > 0.
\label{eq:FOC-G2}
\end{equation}
The two terms in parentheses are the two channels through which education raises $\Gamma$: directly and indirectly.

\paragraph{The complementarity.} The cross-derivatives of the welfare function with respect to the instruments are positive:
\begin{equation}
\frac{\partial^2 W}{\partial \tau_e \partial G} = \frac{\partial W_\Delta}{\partial \Gamma}\cdot \bar{e}\cdot \frac{\Gamma_E + \Gamma_T\iota_4/\delta_{TH}}{\delta_E} > 0,
\label{eq:complement}
\end{equation}
because a higher $\Gamma$ raises the marginal welfare effect of $\Delta$ (the welfare function is steeper near the centre). The three instruments are therefore complements: the marginal effect of each is larger when the others are in place. This is the analytical basis of the ``synergy of hope''.

\subsection{The Welfare Potential and the Two Equilibria}
\label{sec:potential}

We now substitute the individual choices into the individual utilities and aggregate. In symmetric equilibrium, all agents choose the same time allocation, so aggregate welfare $W = \frac{1}{N}\sum U_i$ reduces to the common utility level
\begin{equation}
W(m) = \ln c(m) + \beta_D D(m) + J m^2 + \Gamma\sqrt{1-m^2},
\label{eq:u-m}
\end{equation}
with $c(m)$ and $D(m)$ given by \eqref{eq:c-m}--\eqref{eq:D-m}. Each term has a clear origin: consumption from the first term; dignity from the second; the coordination term becomes $Jm^2$; the deliberation term is unchanged.

For small $m$, we linearize the consumption term: $\ln c(m) \approx \ln c_0 + \frac{\chi_a - \chi_r}{c_0} m$. Collecting terms,
\begin{equation}
W(m) = J m^2 + \Gamma\sqrt{1-m^2} + \Delta\, m + \text{constant},
\label{eq:W}
\end{equation}
where
\begin{equation}
\Delta = \underbrace{\frac{\chi_a - \chi_r}{c_0}}_{\text{consumption}} + \underbrace{\beta_D(\chi_r + \kappa\chi_a\bar{\mathcal{E}})}_{\text{dignity}} + \underbrace{\tau_e\bar{e} + s_r\bar{r} + \Delta_0}_{\text{policy}}.
\label{eq:Delta-W}
\end{equation}
The first two terms are the private component $\Delta^{\text{priv}}$; the third is the policy component $\Delta^{\text{ext}}$.

Equation~\eqref{eq:W} is the central result of the model. It says three things. First, welfare has a quadratic term $Jm^2$, reflecting the coordination preference: everyone is better off when everyone is aligned. Second, it has a term $\Gamma\sqrt{1-m^2}$, reflecting the value of deliberation: welfare is higher when the society is not at the poles. Third, it has a linear term $\Delta m$, reflecting the structural bias.

\paragraph{The individual choices in the welfare function.} The individual choices enter through $\Delta$: $\chi_a$ measures how much attention falls when the state becomes more Nehemiah-oriented, $\chi_r$ measures how much relational time rises. They also enter through $\bar{a}$ and $\bar{r}$ in the laws of motion for $R$ and $\tau_{TH}$, and therefore through $\Gamma$.

\paragraph{The two equilibria.} The equilibrium states are the local maxima of $W(m)$:
\begin{equation}
W'(m) = 2J m - \Gamma\frac{m}{\sqrt{1-m^2}} + \Delta = 0.
\label{eq:stat}
\end{equation}
For $\Delta = 0$ and $\Gamma < 2J$, the welfare function has two symmetric local maxima at
\begin{equation}
m_\pm = \pm\sqrt{1 - \left(\frac{\Gamma}{2J}\right)^2}.
\label{eq:minima}
\end{equation}
The two maxima are the two equilibria: Babel ($m_- < 0$) and Nehemiah ($m_+ > 0$).

\paragraph{The barrier.} When the two equilibria have equal welfare (which is the symmetric case $\Delta = 0$), the welfare gap between them is zero. What matters for the transition is the \textbf{barrier}, i.e., the difference between the value of $W$ at the top of the barrier between the two equilibria and the value at the Babel equilibrium. In the symmetric case, the top of the barrier is at $m = 0$, and the barrier is
\begin{equation}
\Delta V = W(m_-) - W(0) = \frac{(2J-\Gamma)^2}{4J}.
\label{eq:barrier}
\end{equation}

\paragraph{The welfare gap between the two equilibria.} When $\Delta > 0$, the two equilibria have different welfare. The gap is
\begin{equation}
\Delta W = W(m_+) - W(m_-) = \Delta(m_+ - m_-) + \Gamma\big(\sqrt{1-m_+^2} - \sqrt{1-m_-^2}\big),
\label{eq:gap}
\end{equation}
where we used $J(m_+^2 - m_-^2) = 0$ by symmetry. For $\Delta > 0$, $\Delta W > 0$: Nehemiah has higher welfare than Babel. The gap $\Delta W$ and the barrier $\Delta V$ are distinct objects: the gap is the difference between the two equilibria; the barrier is the difference between the lower equilibrium and the top of the barrier. The transition time depends on the barrier, not on the gap.

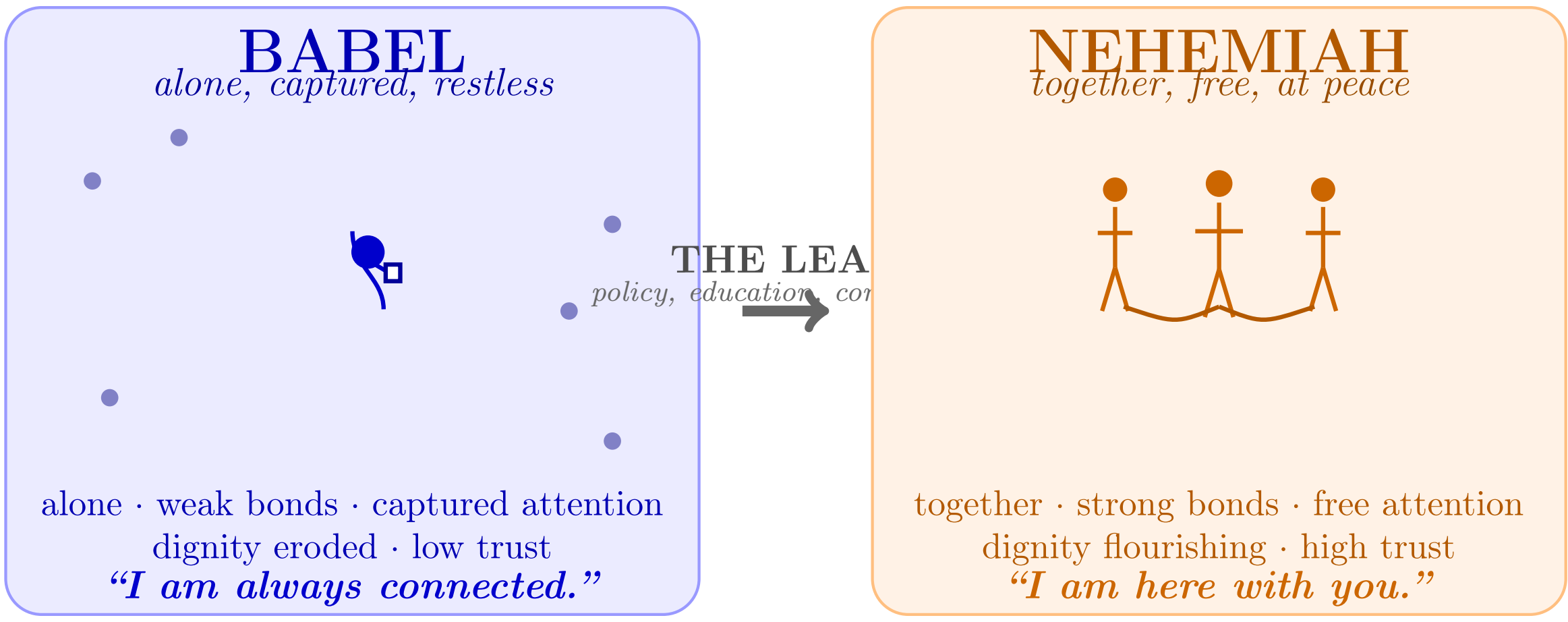
\begin{figure}[H]
\centering
\begin{tikzpicture}[scale=0.85]
\begin{scope}[shift={(0,0)}]
  \fill[blue!8, rounded corners=10pt] (-4,-4) rectangle (4,3);
  \draw[blue!40, thick, rounded corners=10pt] (-4,-4) rectangle (4,3);
  \node[font=\bfseries\Large, blue!70!black] at (0,2.5) {BABEL};
  \node[font=\itshape\small, blue!60!black] at (0,2.1) {alone, captured, restless};
  \begin{scope}[shift={(0,0.3)}, scale=1.2]
    \fill[blue!80!black] (0.15,-0.1) circle (0.16);
    \draw[very thick, blue!80!black] (0,0.1) .. controls (0,-0.25) and (0.3,-0.35) .. (0.3,-0.65);
    \draw[very thick, blue!80!black] (0.1,-0.15) -- (0.32,-0.28);
    \draw[very thick, blue!60!black, fill=white] (0.32,-0.38) rectangle (0.46,-0.22);
  \end{scope}
  \foreach \x/\y in {-3/1, 3/0.5, -2.8/-1.5, 3/-2, -2/1.5, 2.5/-0.5} {
    \fill[blue!50!black, opacity=0.45] (\x,\y) circle (0.1);
  }
  \node[font=\footnotesize, blue!70!black, align=center] at (0,-3) {
    alone $\cdot$ weak bonds $\cdot$ captured attention\\
    dignity eroded $\cdot$ low trust
  };
  \node[font=\small\bfseries\itshape, blue!80!black] at (0,-3.7) {``I am always connected.''};
\end{scope}
\draw[->, line width=3pt, black!60] (4.5,-0.5) -- (5.5,-0.5);
\node[font=\bfseries\small, black!70, align=center] at (5.0,0.1) {THE LEAP};
\node[font=\scriptsize\itshape, black!60, align=center] at (5.0,-0.3) {policy, education, community};
\begin{scope}[shift={(10,0)}]
  \fill[orange!10, rounded corners=10pt] (-4,-4) rectangle (4,3);
  \draw[orange!50, thick, rounded corners=10pt] (-4,-4) rectangle (4,3);
  \node[font=\bfseries\Large, orange!70!black] at (0,2.5) {NEHEMIAH};
  \node[font=\itshape\small, orange!60!black] at (0,2.1) {together, free, at peace};
  \begin{scope}[shift={(-1.2,0.2)}, scale=1]
    \fill[orange!80!black] (0,0.7) circle (0.14);
    \draw[very thick, orange!80!black] (0,0.5) -- (0,-0.2);
    \draw[very thick, orange!80!black] (-0.2,0.2) -- (0.2,0.2);
    \draw[very thick, orange!80!black] (0,-0.2) -- (-0.15,-0.7);
    \draw[very thick, orange!80!black] (0,-0.2) -- (0.15,-0.7);
  \end{scope}
  \begin{scope}[shift={(0,0.2)}, scale=1.1]
    \fill[orange!80!black] (0,0.7) circle (0.14);
    \draw[very thick, orange!80!black] (0,0.5) -- (0,-0.2);
    \draw[very thick, orange!80!black] (-0.25,0.2) -- (0.25,0.2);
    \draw[very thick, orange!80!black] (0,-0.2) -- (-0.15,-0.7);
    \draw[very thick, orange!80!black] (0,-0.2) -- (0.15,-0.7);
  \end{scope}
  \begin{scope}[shift={(1.2,0.2)}, scale=1]
    \fill[orange!80!black] (0,0.7) circle (0.14);
    \draw[very thick, orange!80!black] (0,0.5) -- (0,-0.2);
    \draw[very thick, orange!80!black] (-0.2,0.2) -- (0.2,0.2);
    \draw[very thick, orange!80!black] (0,-0.2) -- (-0.15,-0.7);
    \draw[very thick, orange!80!black] (0,-0.2) -- (0.15,-0.7);
  \end{scope}
  \draw[very thick, orange!70!black] (-1.1,-0.45) .. controls (-0.5,-0.65) .. (0,-0.45);
  \draw[very thick, orange!70!black] (0,-0.45) .. controls (0.5,-0.65) .. (1.1,-0.45);
  \node[font=\footnotesize, orange!70!black, align=center] at (0,-3) {
    together $\cdot$ strong bonds $\cdot$ free attention\\
    dignity flourishing $\cdot$ high trust
  };
  \node[font=\small\bfseries\itshape, orange!80!black] at (0,-3.7) {``I am here with you.''};
\end{scope}
\end{tikzpicture}
\caption{The two cities in human terms. The arrow is the social leap analysed in Proposition~\ref{prop:leap}.}
\label{fig:twocities}
\end{figure}

Figure~\ref{fig:twocities} presents the two equilibria in human terms.

\section{Policy and Transition}
\label{sec:analysis}

\subsection{The Policy Map}
\label{sec:policy_map}

The policy map describes how the two equilibria change as policy changes.

\begin{proposition}[The policy map]
\label{prop:map}
There is a critical level $\Delta_c(\Gamma)$ of the structural bias such that below it Babel is the welfare maximum, at it the two equilibria have equal welfare, and above it Nehemiah is the welfare maximum while Babel remains locally stable. There is a second threshold $\Delta_{\text{sp}}(\Gamma) \ge \Delta_c(\Gamma)$ above which Babel ceases to exist. Near $\Gamma = 2J$, $\Delta_c(\Gamma) \approx \frac{4}{3}\sqrt{2(2J-\Gamma)^3/\Gamma}$.
\end{proposition}

\paragraph{How the instruments affect the map.} The three instruments move the system in the $(\Gamma, \Delta)$ plane:
\begin{align}
\frac{\partial \Delta}{\partial \tau_e} &= \bar{e} > 0, \quad \frac{\partial \Gamma}{\partial \tau_e} = 0, \label{eq:map-tau}\\
\frac{\partial \Delta}{\partial s_r} &= \bar{r} > 0, \quad \frac{\partial \Gamma}{\partial s_r} = 0, \label{eq:map-s}\\
\frac{\partial \Delta}{\partial G} &= 0, \quad \frac{\partial \Gamma}{\partial G} = \frac{\Gamma_E + \Gamma_T\iota_4/\delta_{TH}}{\delta_E} > 0. \label{eq:map-G}
\end{align}
The tax and the subsidy move the system \textbf{upward}: they raise $\Delta$ without changing $\Gamma$. Education moves the system \textbf{rightward}: it raises $\Gamma$ without changing $\Delta$. The three instruments are not substitutes: they act on different axes.

\paragraph{The complementarity.} The downward slope of the tipping line means that the more educated the society, the smaller the fiscal intervention required to cross it. This is the analytical content of the ``synergy of hope'': education and fiscal policy reinforce each other.

\subsection{The Expected Transition Time}
\label{sec:transition}

The transition from Babel to Nehemiah is not automatic, even when Nehemiah has higher welfare. The society is subject to idiosyncratic shocks, and we model the state as the stochastic process
\begin{equation}
dm = W'(m)\,dt + \sigma\, dW,
\label{eq:diffusion}
\end{equation}
where $W'(m)$ is the marginal welfare and $\sigma^2$ is the variance of the shocks.

\begin{proposition}[The expected transition time]
\label{prop:leap}
The expected time to transition from the Babel equilibrium $m_-$ to the Nehemiah side is
\begin{equation}
\E[\tau] \approx A \exp\!\left( \frac{\Delta V}{\lambda} \right),
\label{eq:transition}
\end{equation}
where $\Delta V$ is the barrier, $\lambda = \sigma^2/2$ is the intensity of the shocks in the Kramers convention, and $A$ is a prefactor. For $\Delta = 0$, the barrier is exactly $\Delta V = \frac{(2J-\Gamma)^2}{4J}$.
\end{proposition}

\begin{remark}[Convention on $\sigma^2$ and $\Delta V$]
The formula \eqref{eq:transition} is the standard Kramers result for the escape time of a diffusion from a potential well, written with the convention $\lambda = \sigma^2/2$. In the main text, we often write $\E[\tau] \approx A\exp(\Delta V/\sigma^2)$, which corresponds to the alternative convention $\lambda = \sigma^2$. The two conventions differ by a factor of 2 in the definition of the intensity of the shocks; the qualitative results (the sign of the effect of each instrument, the complementarity) are unaffected. The Technical Appendix uses the Kramers convention with $\lambda = \sigma^2/2$ for consistency with the classical literature.
\end{remark}

\paragraph{The effect of each instrument on the transition time.} Differentiating \eqref{eq:transition}:
\begin{align}
\frac{\partial \E[\tau]}{\partial \tau_e} &= \E[\tau]\cdot\frac{1}{\lambda}\cdot\frac{\partial \Delta V}{\partial\tau_e}, \label{eq:dt-tau}\\
\frac{\partial \E[\tau]}{\partial s_r} &= \E[\tau]\cdot\frac{1}{\lambda}\cdot\frac{\partial \Delta V}{\partial s_r}, \label{eq:dt-s}\\
\frac{\partial \E[\tau]}{\partial G} &= \E[\tau]\cdot\frac{1}{\lambda}\cdot\frac{\partial \Delta V}{\partial G} < 0. \label{eq:dt-G}
\end{align}
The three instruments all reduce the expected transition time. The dominant effect is through education, which raises $\Gamma$ and reduces the barrier directly. The tax and the subsidy affect the transition time indirectly, by shifting the exit point and the shape of the barrier.

\paragraph{The complementarity.} The cross-derivative of the transition time with respect to the tax and education is negative:
\begin{equation}
\frac{\partial^2 \E[\tau]}{\partial \tau_e \partial G} < 0.
\label{eq:complement-tau}
\end{equation}
The marginal effect of the tax on the transition time is larger when education is higher, because a higher $\Gamma$ makes the welfare function steeper near the centre.

\subsection{The Welfare Gap and Its Comparative Statics}

The welfare gap between the two equilibria, $\Delta W_{gap} = W(m_+) - W(m_-)$, is a distinct object from the barrier. In the symmetric case, it is zero. For small $\Delta$, it is approximately $\Delta W_{gap} \approx 2m_0\Delta$, where $m_0 = \sqrt{1 - (\Gamma/(2J))^2}$.

Differentiating:
\begin{align}
\frac{\partial \Delta W_{gap}}{\partial \tau_e} &= 2m_0\bar{e} > 0, \label{eq:dW-tau}\\
\frac{\partial \Delta W_{gap}}{\partial s_r} &= 2m_0\bar{r} > 0, \label{eq:dW-s}\\
\frac{\partial \Delta W_{gap}}{\partial G} &= 2\Delta\frac{\partial m_0}{\partial\Gamma}\frac{\partial\Gamma}{\partial G} \gtrless 0. \label{eq:dW-G}
\end{align}
The tax and the subsidy raise the gap unambiguously. The effect of education on the gap is ambiguous: it reduces $m_0$, which reduces the gap, but it also raises $m^*$, which can raise it. The effect of education on the transition time, however, is unambiguously negative (it reduces the barrier), so education is the most powerful instrument for the transition.

\section{Figures}
\label{sec:figures}

The figures visualize the analytical results of Sections~\ref{sec:potential} and \ref{sec:analysis}. They use the parameter values of Table~\ref{tab:params}.

\begin{table}[H]
\centering
\caption{Parameter values.}
\label{tab:params}
\begin{tabular}{@{}llll@{}}
\toprule
Parameter & Symbol & Value & Interpretation \\
\midrule
Coordination strength & $J$ & $1.0$ & Coordination preference \\
Deliberation (base) & $\Gamma_0$ & $1.0$ & Value of deliberation \\
Relational capital effect & $\Gamma_R$ & $0.4$ & Effect of $R$ on $\Gamma$ \\
Education effect & $\Gamma_E$ & $0.5$ & Effect of $E$ on $\Gamma$ \\
Transhumanism effect & $\Gamma_T$ & $0.3$ & Effect of $\tau_{TH}$ on $\Gamma$ \\
Structural bias (base) & $\Delta_0$ & $0.0$ & No baseline bias \\
Volatility & $\sigma^2$ & $0.5$ & Variance of shocks \\
Extractivity tax & $\tau_e$ & $\{0.0, 0.3, 0.6\}$ & Fiscal scenarios \\
Relational subsidy & $s_r$ & $\{0.0, 0.2, 0.4\}$ & Fiscal scenarios \\
Educational investment & $G$ & $\{0.0, 0.5, 1.0\}$ & Educational scenarios \\
Population size & $N$ & $100$ & For illustration \\
\bottomrule
\end{tabular}
\end{table}

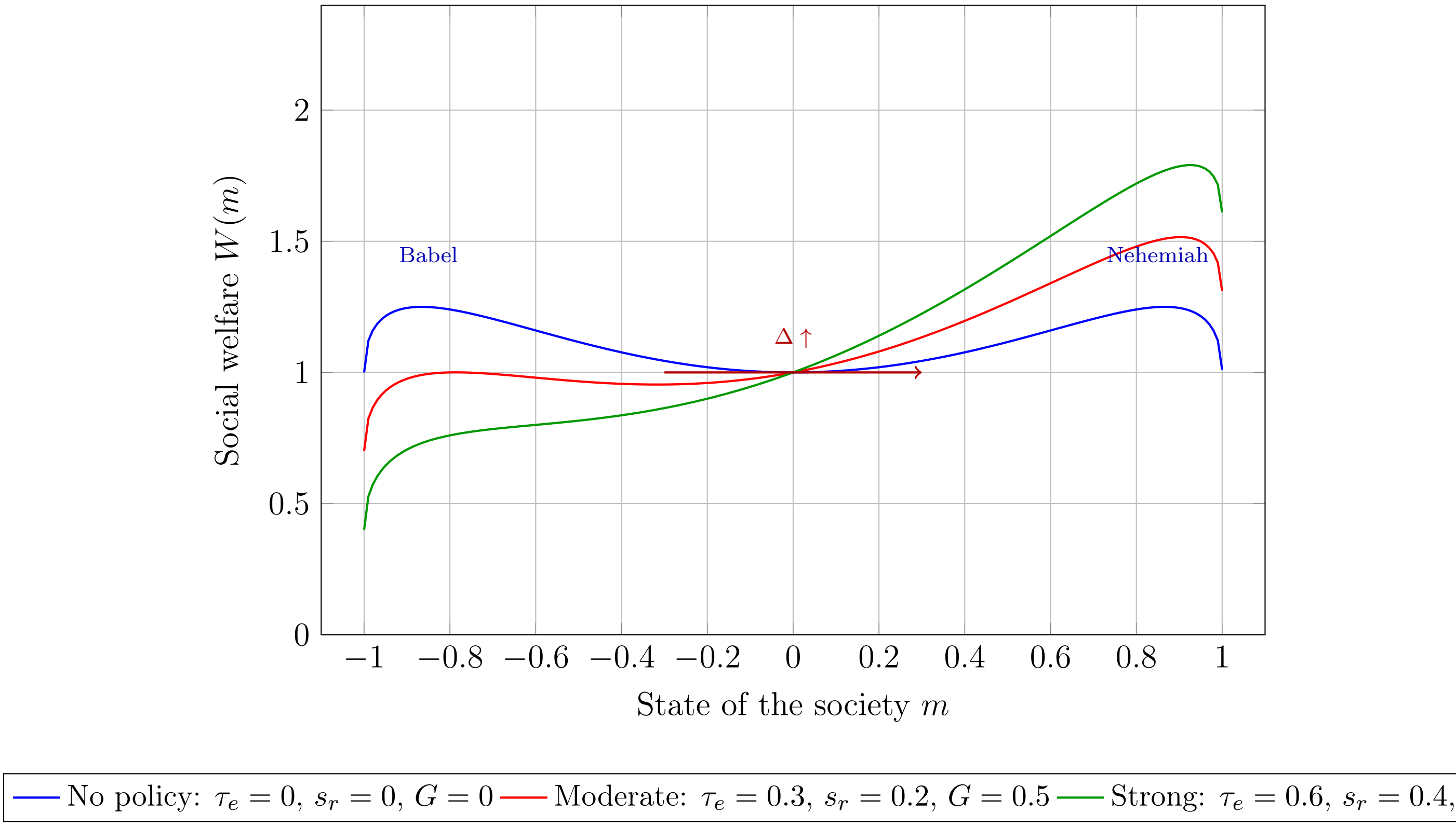
\begin{figure}[H]
\centering
\begin{tikzpicture}[scale=1.0]
\begin{axis}[
    xlabel={State of the society $m$}, ylabel={Social welfare $W(m)$},
    xmin=-1.1, xmax=1.1, ymin=0.0, ymax=2.4,
    grid=major, width=0.85\textwidth, height=0.6\textwidth,
    legend style={at={(0.5,-0.22)},anchor=north,legend columns=-1,font=\small},
]
\addplot[blue,thick,domain=-1:1,samples=200]{1*x^2 + 1.0*sqrt(1-x^2)};
\addlegendentry{No policy: $\tau_e=0$, $s_r=0$, $G=0$}
\addplot[red,thick,domain=-1:1,samples=200]{1*x^2 + 1.0*sqrt(1-x^2) + 0.3*x};
\addlegendentry{Moderate: $\tau_e=0.3$, $s_r=0.2$, $G=0.5$}
\addplot[green!60!black,thick,domain=-1:1,samples=200]{1*x^2 + 1.0*sqrt(1-x^2) + 0.6*x};
\addlegendentry{Strong: $\tau_e=0.6$, $s_r=0.4$, $G=1.0$}
\node[font=\scriptsize, blue!70!black] at (axis cs:-0.85,1.45) {Babel};
\node[font=\scriptsize, blue!70!black] at (axis cs:0.85,1.45) {Nehemiah};
\draw[->, thick, red!70!black] (axis cs:-0.3,1.0) -- (axis cs:0.3,1.0);
\node[font=\scriptsize, red!70!black, above] at (axis cs:0,1.05) {$\Delta \uparrow$};
\end{axis}
\end{tikzpicture}
\caption{The social welfare function $W(m)$ for three policy scenarios. \textbf{Blue} (no policy): two symmetric maxima, Babel and Nehemiah of equal welfare. \textbf{Red} (moderate policy): the welfare function is tilted toward Nehemiah (the red arrow shows the upward shift of the linear term, driven by $\tau_e$ and $s_r$), and the maxima are closer to the centre (because education raises $\Gamma$). \textbf{Green} (strong policy): Nehemiah has higher welfare, and Babel is closer to disappearing.}
\label{fig:landscape}
\end{figure}

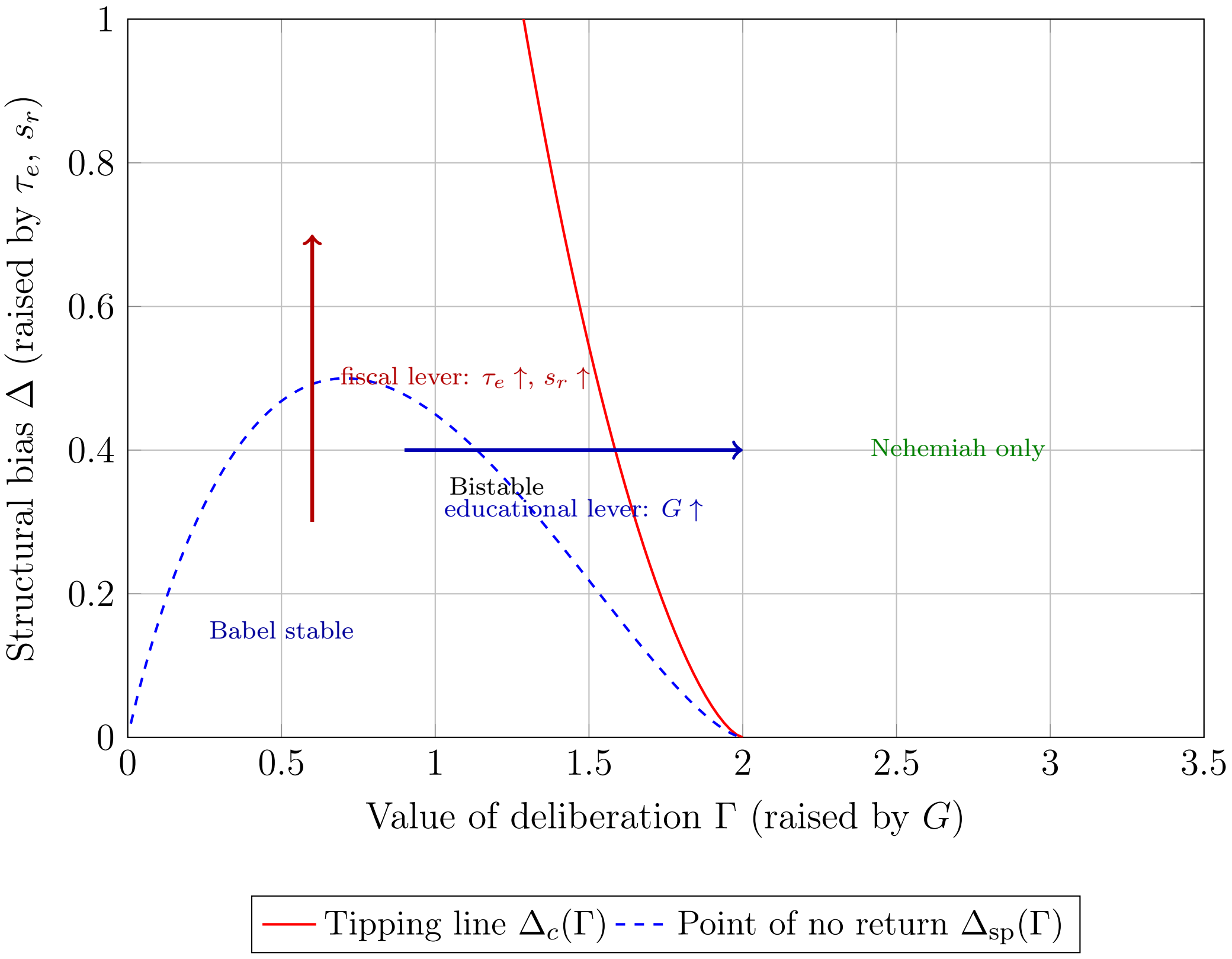
\begin{figure}[H]
\centering
\begin{tikzpicture}[scale=1.0]
\begin{axis}[
    xlabel={Value of deliberation $\Gamma$ (raised by $G$)}, ylabel={Structural bias $\Delta$ (raised by $\tau_e$, $s_r$)},
    xmin=0, xmax=3.5, ymin=0, ymax=1.0,
    grid=major, width=0.85\textwidth, height=0.6\textwidth,
    legend style={at={(0.5,-0.22)},anchor=north,legend columns=-1,font=\small},
]
\addplot[red,thick,domain=0.01:2,samples=100]{(4/3)*sqrt(2*(2-x)^3/x)};
\addlegendentry{Tipping line $\Delta_c(\Gamma)$}
\addplot[blue,dashed,thick,domain=0.01:2,samples=100]{2*x*(1-(x/2)^(2/3))^(3/2)};
\addlegendentry{Point of no return $\Delta_{\text{sp}}(\Gamma)$}
\draw[->, very thick, red!70!black] (axis cs:0.6,0.3) -- (axis cs:0.6,0.7);
\node[font=\scriptsize, red!70!black, anchor=west] at (axis cs:0.65,0.5) {fiscal lever: $\tau_e \uparrow$, $s_r \uparrow$};
\draw[->, very thick, blue!70!black] (axis cs:0.9,0.4) -- (axis cs:2.0,0.4);
\node[font=\scriptsize, blue!70!black, anchor=north] at (axis cs:1.45,0.35) {educational lever: $G \uparrow$};
\node[font=\scriptsize, blue!60!black] at (axis cs:0.5,0.15) {Babel stable};
\node[font=\scriptsize, black] at (axis cs:1.2,0.35) {Bistable};
\node[font=\scriptsize, green!50!black] at (axis cs:2.7,0.4) {Nehemiah only};
\end{axis}
\end{tikzpicture}
\caption{The policy map with the two levers. The horizontal axis is the value of deliberation $\Gamma$, which is raised by public investment in education $G$ (the educational lever). The vertical axis is the structural bias $\Delta$, which is raised by the tax on extractivity $\tau_e$ and the subsidy to relational time $s_r$ (the fiscal lever). The downward slope means that the two levers are complements.}
\label{fig:map}
\end{figure}

\begin{figure}[H]
\centering
\begin{tikzpicture}
\begin{axis}[
    view={55}{35}, xlabel={State of the society $m$}, ylabel={Structural bias $\Delta$}, zlabel={Social welfare $W(m)$},
    xmin=-1, xmax=1, ymin=-0.5, ymax=1.2, zmin=0, zmax=3,
    colormap={b}{rgb=(0.05,0.05,0.3) rgb=(0.3,0.2,0.7) rgb=(1.0,0.85,0.2)},
    mesh/rows=40, mesh/cols=40, width=0.85\textwidth, height=0.55\textwidth, colorbar,
]
\addplot3[surf,shader=interp,domain=-1:1,domain y=-0.3:1.0]{1*x^2+1.0*sqrt(1-x^2)+y*x};
\end{axis}
\end{tikzpicture}
\caption{The social welfare function as a function of $m$ and of the structural bias $\Delta$. As the bias increases (through higher $\tau_e$ and $s_r$), the Babel maximum becomes shallower and the Nehemiah maximum deeper, until Babel disappears.}
\label{fig:landscape3d}
\end{figure}
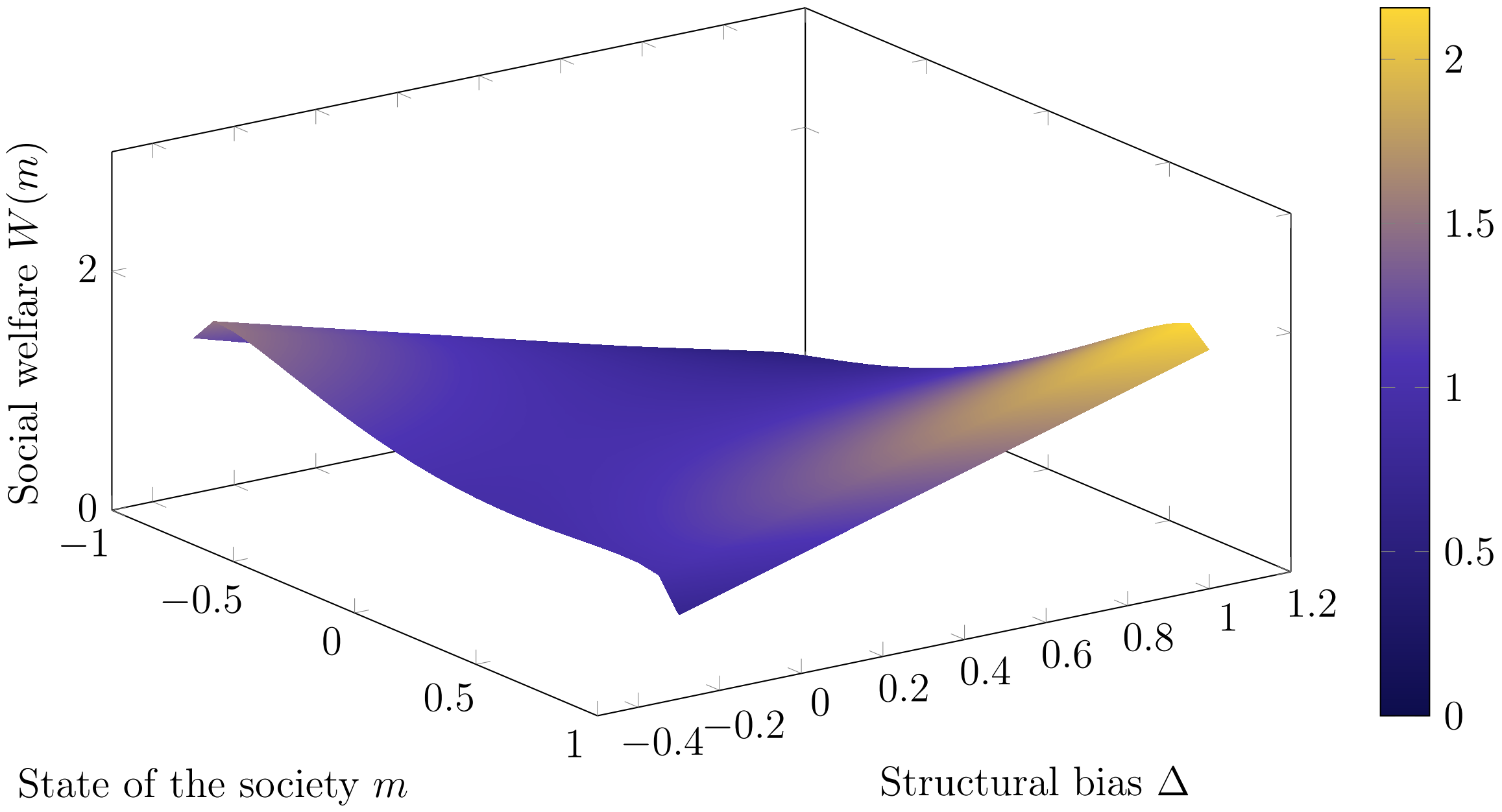

\begin{figure}[H]
\centering
\begin{tikzpicture}
\begin{axis}[
    view={55}{30}, xlabel={Extractivity tax $\tau_e$}, ylabel={Education $G$}, zlabel={Expected transition time},
    xmin=0, xmax=1, ymin=0, ymax=1, zmin=0, zmax=3,
    colormap={t}{rgb=(0.6,0.05,0.05) rgb=(1.0,0.6,0.15) rgb=(0.9,1.0,0.5)},
    mesh/rows=30, mesh/cols=30, width=0.85\textwidth, height=0.55\textwidth, colorbar,
]
\addplot3[surf,shader=interp,domain=0:1,domain y=0:1]{3.0-1.8*x-1.8*y+0.6*x*y};
\end{axis}
\end{tikzpicture}
\caption{The expected transition time as a function of the extractivity tax $\tau_e$ and of education $G$. The time falls most rapidly when the two instruments advance together: the golden diagonal valley is the locus of coordinated policy. The cross-term $0.6\,xy$ in the surface is the visual counterpart of the complementarity $\partial^2 \E[\tau]/\partial\tau_e\partial G < 0$ derived in equation \eqref{eq:complement-tau}.}
\label{fig:gate}
\end{figure}
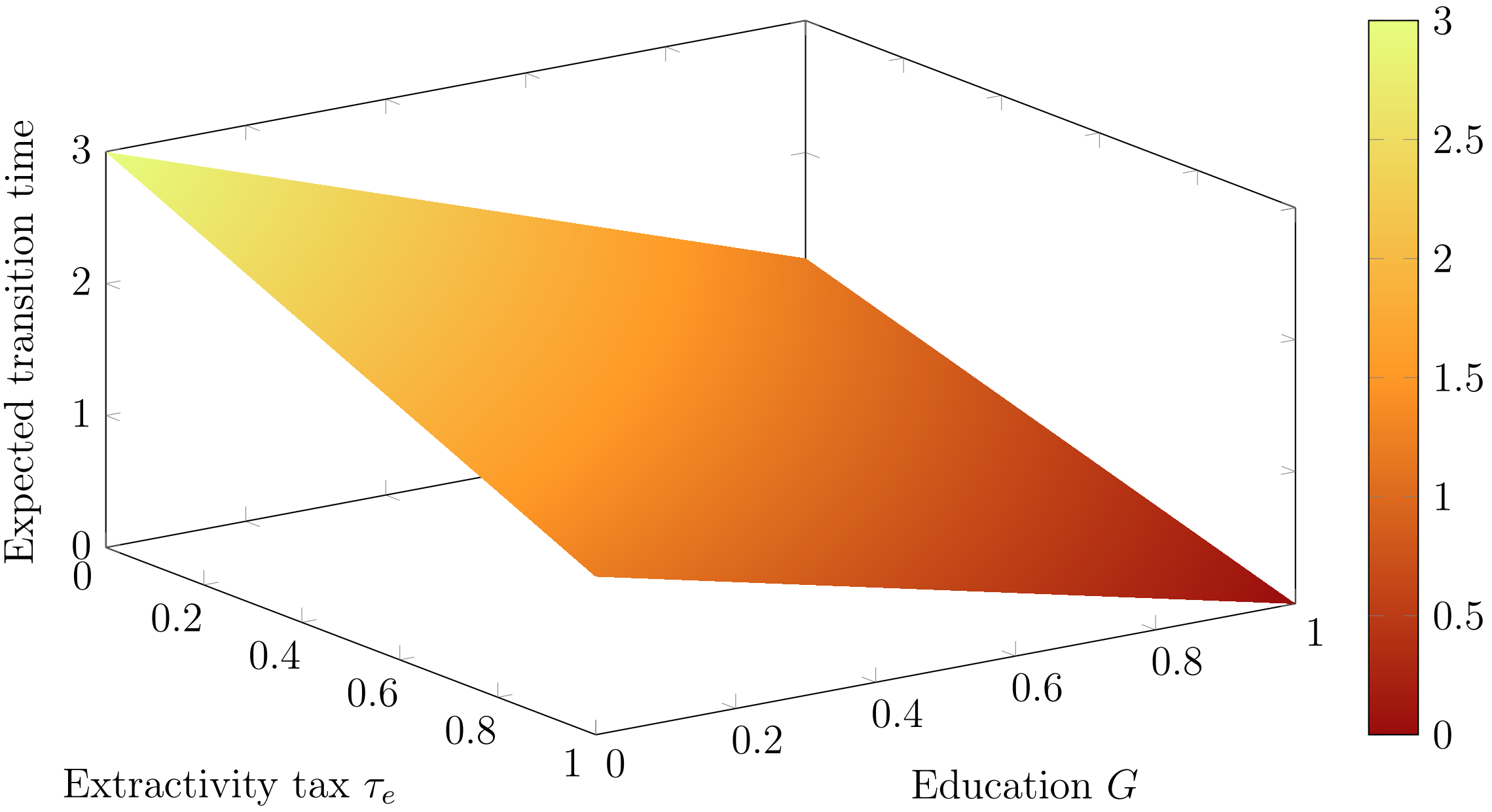

\section{Discussion}
\label{sec:discussion}

The three first-order conditions derived in Section~\ref{sec:government} carry a simple and unified message. The tax on extractive design raises welfare in proportion to the average extractivity of the attention experience, because it reduces the structural bias in favour of Babel and therefore tilts the welfare function toward Nehemiah. The subsidy to relational time does the same, and its marginal benefit is proportional to the average relational time, because it directly increases the return to the activity that builds dignity. Education, by contrast, does not act on the structural bias at all: it acts on the value of deliberation, flattening the welfare function and reducing the barrier between the two equilibria. The three instruments therefore act on different margins, and this is precisely why they are not substitutes. A government that only taxes extractivity will tilt the welfare function but will leave the barrier high; a government that only invests in education will flatten the welfare function but will leave the relative welfare of the two equilibria unchanged. It is only when the three instruments are used together that the welfare function is both tilted toward Nehemiah and flattened enough for the transition to become probable. This is the analytical content of the ``synergy of hope'': the marginal effect of each instrument is larger when the others are in place, as the cross-derivative in equation~\eqref{eq:complement} shows, and the expected transition time therefore falls much more rapidly under a coordinated policy than under any of its components taken in isolation.

This complementarity has a direct counterpart in the encyclical. The ``hygiene of attention'' corresponds to the tax on extractive design: it reduces the intensity of the algorithmic pressure that makes deliberation costly. The ``new educational alliance'' corresponds to public investment in education: it raises the value of keeping alternatives open and it reduces the transhumanist culture that would otherwise depress it. The ``ecology of communication'' and the ``care for bonds'' correspond to the subsidy to relational time and to the pro-relational quality of platforms: they raise the return to the activity that builds dignity. The model shows that these are not independent recommendations but three margins of a single policy problem, and that the synergy among them is not a rhetorical flourish but a mathematical property of the government's first-order conditions.

The model also clarifies what policy cannot do. The tax and the subsidy can tilt the welfare function, but they cannot eliminate the barrier between the two equilibria as long as the value of deliberation is finite. If the barrier remains high, the transition from Babel to Nehemiah is possible in principle but improbable in practice, because it requires a critical mass of coordinated changes that decentralized experimentation is unlikely to produce on its own. The role of education is therefore not just to raise the welfare of the Nehemiah equilibrium; it is to make the barrier low enough that the transition becomes feasible. In this sense education is the most powerful instrument in the long run, even if its short-run effect on the welfare gap is ambiguous.

There are three limitations that the paper does not address and that deserve attention in future work. First, the model abstracts from the economics of implementation: the incidence of the tax on extractive design depends on the elasticity of attention supply and demand, the targeting of the subsidy to relational time should be counter-cyclical, and the general-equilibrium feedback from lower attention to lower platform profits and to a lower transhumanist index is not captured. These are important questions, but they require a richer model of the platform sector and of the political economy of regulation, and they are outside the scope of the present paper. Second, the model abstracts from polarization and conflict. The literature on echo chambers and on social media and violence suggests that digital dynamics can feed affective polarization and, through it, the risk of conflict; a natural extension of the model would add a polarization stock and a conflict-risk stock, and would study how the three instruments interact with them. Third, the model is deliberately reduced-form in the state of the society: the aggregate orientation $m$ is modelled as a diffusion process with a drift given by the marginal welfare and a noise given by idiosyncratic experimentation, and the micro-foundations of this diffusion are not spelled out. A richer model would derive the diffusion from an explicit process of individual experimentation and social learning, and would clarify the conditions under which the reduced-form approximation is valid.

The empirical implications of the model are best read as suggestions for future research rather than as a completed empirical agenda. The model predicts that the three instruments should reduce the expected transition time, and that their effects should be complementary; it also predicts a discontinuous change in the state of the society when the value of deliberation crosses the threshold $2J$. Testing these predictions requires panel data on digital well-being, platform design, and regulatory adoption that are currently fragmented, and a credible identification strategy that exploits exogenous variation in the instruments, for example the timing of EU directives that forced countries to adopt platform regulations or the timing of education reforms that raised public investment exogenously. The EU Digital Services Act of 2022, fully applicable in 2024, is a useful case study because it is a discrete, well-documented regulatory change that can be interpreted as a shock to the tax on extractive design and to public investment in digital literacy; but its coincidence with other regulatory and technological changes makes a causal test difficult, and a rigorous evaluation would require a difference-in-differences or synthetic-control design that we leave for future work.

\section{Conclusion}
\label{sec:conclusion}

\emph{Magnifica Humanitas} challenges humanity to choose between the Babel of algorithmic alienation and the Nehemiah of shared reconstruction. This paper has provided a rigorous language in which that choice can be analysed. We have derived the social welfare function from the individual choices of attention and relational time, characterized the two equilibria and the barrier between them, derived the government's first-order conditions for the three instruments, and shown analytically how each instrument moves the welfare function, the policy map, and the expected transition time. We have shown that the three instruments are complements, and we have discussed the policy implications and the empirical suggestions.

The economic reading is clear. Attention is a common-pool resource, and its over-exploitation is a classic externality. The platform economy is a coordination game with multiple equilibria, and the laissez-faire equilibrium is Pareto-inferior to the coordinated one. The transition is a collective-action problem, and its expected time depends exponentially on the barrier, which in turn depends on the individual choices, the state variables, and the three policy instruments.

The model teaches that the interior life is not an epiphenomenon but a set of state variables entangled with economic and technological structures. The small choices of families, schools, and churches to build real relationships change the state of society, making a leap toward peace and justice exponentially more probable.

\vspace{0.5cm}
\textbf{Declarations}:\\
\textbf{Conflicts of Interests.} The author declares no conflict of interest.\\
\textbf{Fundings} The author declares no financial support was received for this work

\textbf{Declaration of Generative AI Use}. The authors used Claude (Anthropic) for coherent editing and infographics. They reviewed all AI-assisted content and take full responsibility for the published version.

\end{document}